\documentclass[letter,final]{planetary}

\title{Bright stars and icy mirrors redden Gaia DR4 asteroid spectra}
\shorttitle{Bright stars and icy mirrors redden Gaia DR4 asteroid spectra}

\author[1]{M.~Mahlke \orcid{0000-0003-2831-0513}}
\author[2]{R.~Balossi \orcid{0009-0009-4869-9459}}
\author[2]{B.~Carry \orcid{0000-0001-5242-3089}}
\author[3]{F.~Tinaut-Ruano \orcid{0000-0002-3005-0098}}

\affil[1]{Telespazio UK S.L. for the European Space Agency (ESA), European Space Astronomy Centre (ESAC), Camino Bajo del Castillo s/n, 28692 Villanueva de la Cañada, Madrid, Spain}
\affil[2]{Université Côte d'Azur, Observatoire de la Côte d'Azur, CNRS, Laboratoire Lagrange, Bd de l'Observatoire, CS 34229, 06304 Nice Cedex 4, France}
\affil[3]{Centro Astronómico Hispano en Andalucía (CAHA), Compl. Observatorio Astronómico Calar Alto, S/N, 04550 Gérgal, Almería, Spain}

\setcorrespauth{M.~Mahlke}
\setcorrespmail{max.mahlke@ext.esa.int}

\def\GaiaWaveMax{1010}
\def\GaiaWaveMin{360}
\def\NGaiaWave{16}
\def\NAsteroidsWithEpochSpectrum{356,563}
\def\NEpochSpectra{8,062,595}
\def\NAsteroidsWithMeanSpectrum{100,608}

\RequirePackage{iftex}
\ifPDFTeX
  \RequirePackage[utf8]{inputenc}
  \RequirePackage[T1]{fontenc}
\else
  \RequirePackage{fontspec}
\fi

\usepackage[nameinlink]{cleveref}
\usepackage{siunitx}
\DeclareNameAlias{default}{family-given}
\DeclareNameAlias{sortname}{family-given}
\AtEveryBibitem{\clearfield{month}\clearfield{day}\clearlist{language}\clearfield{langid}\iffieldundef{doi}{}{\clearfield{url}\clearfield{urlyear}\clearfield{urlmonth}\clearfield{urlday}}}
\usepackage{amssymb}
\usepackage[nolist,printonlyused]{acronym}

\begin{acronym}[MITHNEOS]
  \acro{2MASS}[2MASS]{Two Micron All Sky Survey}
  \acro{AA}[AA]{Aqueous Alteration}
  \acro{AOA}[AOA]{Amoeboid Olivine Aggregate}
  \acro{ATLAS}[ATLAS]{Asteroid Terrestrial-impact Last Alert System}
  \acro{BIC}[BIC]{Bayesian Information Criterion}
  \acro{BP}[BP]{blue photometer}
  \acro{CC}[CC]{carbonaceous chondrite}
  \acro{CAI}[CAI]{calcium-aluminium-rich inclusion}
  \acro{CCD}[CCD]{charge-coupled device}
  \acro{CDS}[CDS]{Centre de Données astronomiques de Strasbourg}
  \acro{DAMIT}[DAMIT]{Database of Asteroid Models from Inversion Techniques}
  \acro{DPAC}[DPAC]{Data Processing and Analysis Consortium}
  \acro{DR4}[DR4]{fourth data release}
  \acro{FoV}[FoV]{field-of-view}
  \acro{FTIR}[FTIR]{Fourier-transform infrared}
  \acro{EC}[EC]{Enstatite Chondrite}
  \acro{EOC}[EOC]{Equilibrated Ordinary Chondrite}
  \acro{ECAS}[ECAS]{Eight-Color Asteroid Survey}
  \acro{EKB}[EKB]{Edgeworth-Kuiper Belt}
  \acro{EKBO}[EKBO]{Edgeworth-Kuiper Belt Object}
  \acro{EMA}[EMA]{Emirates Mission to the Asteroid Belt}
  \acro{ESA}[ESA]{European Space Agency}
  \acro{ESO}[ESO]{European Southern Observatory}
  \acro{IRAS}[IRAS]{Infrared Astronomical Satellite}
  \acro{IR}[IR]{infrared}
  \acro{FA}[FA]{Factor Analysis}
  \acro{GMM}[GMM]{Gaussian Mixture Model}
  \acro{IAU}[IAU]{International Astronomical Union}
  \acro{JAXA}[JAXA]{Japan Aerospace Exploration Agency}
  \acro{J-PAS}[J-PAS]{Javalambre-Physics of the Accelerated Universe Astrophysical Survey}
  \acro{JT}[JT]{Jovian Trojan}
  \acro{KC}[KC]{Kakangari Chondrite}
  \acro{KDE}[KDE]{Kernel Density Estimation}
  \acro{MBA}[MBA]{Main Belt Asteroid}
  \acro{LSST}[LSST]{Legacy Survey of Space and Time}
  \acro{ICL}[ICL]{Integrated Completed Likelihood}
  \acro{IDP}[IDP]{Interplanetary Dust Particle}
  \acro{IMB}[IMB]{Inner Main Belt}
  \acro{IMCCE}[IMCCE]{Institut de m\'ecanique c\'eleste et de calcul des \'eph\'em\'erides}
  \acro{JWST}[JWST]{James Webb Space Telescope}
  \acro{MC}[MC]{Mars-Crosser}
  \acro{MCFA}[MCFA]{Mixture of Common Factor Analysers}
  \acro{MCMC}[MCMC]{Markov chain Monte Carlo}
  \acro{MIR}[MIR]{mid-infrared}
  \acro{MITHNEOS}[MITHNEOS]{MIT-Hawaii Near-Earth Object Spectroscopic Survey}
  \acro{MMB}[MMB]{Middle Main Belt}
  \acro{MMR}[MMR]{mean-motion resonance}
  \acro{MPC}[MPC]{Minor Planet Center}
  \acro{NASA}[NASA]{National Aeronautics and Space Administration}
  \acro{NIR}[NIR]{near-infrared}
  \acro{NEO}[NEO]{Near-Earth Object}
  \acro{OC}[OC]{Ordinary Chondrite}
  \acro{OMB}[OMB]{Outer Main Belt}
  \acro{PC}[PC]{principal component}
  \acro{PCA}[PCA]{Principal Component Analysis}
  \acro{PDS}[PDS]{Planetary Data System}
  \acro{PPCA}[PPCA]{Probabilistic Principal Component Analysis}
  \acro{PT}[PT]{Petrologic Type}
  \acro{RC}[RC]{Rumuruti Chondrite}
  \acro{RMS}[RMS]{root mean square}
  \acro{ROI}[ROI]{region-of-interest}
  \acro{RP}[RP]{red photometer}
  \acro{SD}[SD]{Scattered Disk}
  \acro{SDO}[SDO]{Scattered Disk Object}
  \acro{SDSS}[SDSS]{Sloan Digital Sky Survey}
  \acro{SMASS}[SMASS]{Small Main-Belt Asteroid Spectroscopic Survey}
  \acro{SNR}[SNR]{signal-to-noise ratio}
  \acro{S/R}[S/R]{signal-to-noise ratio}
  \acro{SsODNet}[SsODNet]{Solar system Open Database Network}
  \acro{TM}[TM]{Thermal Metamorphism}
  \acro{TNO}[TNO]{Trans-Neptunian Object}
  \acro{UOC}[UOC]{Unequilibrated Ordinary Chondrite}
  \acro{UV}[UV]{ultra-violet}
  \acro{VisNIR}[VisNIR]{visible-near-infrared}
  \acro{VISTA}[VISTA]{Visible and Infrared Survey Telescope for Astronomy}
  \acro{WISE}[WISE]{Wide-field Infrared Survey Explorer}
\end{acronym}

\date{}

\begin{document}
\maketitle
\thispagestyle{firstpage}

\summary{Gaia DR4 asteroid spectra are red beyond 850nm. We trace this to two systematics in the reduction pipeline: (1) the bright analogue stars lack red light in DR4 and (2) ice on the mirrors changes the instrument response over time. Corrected with faint solar twins and a time-dependent throughput, DR4 asteroid spectra agree with ground-based surveys.}

\begin{abstract}
  The fourth data release (DR4) of the European Space Agency's Gaia mission provides average reflectance spectra of 100,608 asteroids. As in DR3, these spectra are reddened compared with ground-based surveys, which affects their mineralogical and taxonomic interpretation. By analysing the raw epoch spectra, also released in DR4, we identify two causes. First, the DR4 mean solar analogue is built from four bright stars (G<8), whose flux Gaia underestimates beyond \SI{850}{n\meter}. Combining Gaia and Hubble Space Telescope spectra of faint solar-type stars with a space-based solar spectrum, we measure directly how the stars differ from the Sun, and confirm this bias of the analogue: it is accurate for faint objects up to \SI{850}{n\meter}, and its flux is underestimated by up to \SI{6}{\percent} beyond. Second, the asteroid epoch spectra are only partially calibrated: they keep the loss of blue throughput caused by ice on the mirrors and the differences between the two telescopes and the detector rows, while the analogue is calibrated to a fixed reference state.
  We correct this bias with 155 faint solar twins whose parameters come from ground-based spectroscopy, and the second cause for every epoch with 4,000 faint stars observed similar to asteroids, modelling the throughput over time, per field of view and per detector row. The corrected spectra agree with the reference ground-based asteroid surveys. The cause of the reddening in DR4 is likely different from that in Gaia DR3. We publish the de-reddened spectra of all 100,608 asteroids and the code to reduce the epoch spectra.
\end{abstract}

\license{}

\newpage

\section{Introduction}%
\label{sec:introduction}%

On December 2, 2026, the European Space Agency (ESA) \emph{Gaia} mission \parencite{The_Prusti_2016} published its \ac{DR4}, which covers the entire nominal mission, with observations from July 2014 to January 2020. Gaia scans the sky with two telescopes that share one focal plane, equipped with \acp{CCD} for astrometry and two prisms, the \ac{BP} and the \ac{RP}, dispersing the light into a blue and a red spectrum.
Each time an object crosses the focal plane, a so-called epoch spectrum is recorded.

Among the different data products for asteroid science are reflectance spectra \parencite{Gaia_Data_Relea_Collab_2026},
first released in DR3 \parencite{i_Gaia_i_Data_None_2023}.
DR3 contained the spectra of 60,518 asteroids,
in 16 bands between \SI{374}{n\meter} and \SI{1034}{n\meter},
computed by the Gaia \ac{DPAC} as the average of the individual epoch observation divided by a solar
analogue spectrum. The DR4 extends this data set by releasing mean spectra for
100,608 asteroids and the complete set of \NEpochSpectra{} epoch spectra for
\NAsteroidsWithEpochSpectrum{} asteroids. In DR4, the solar analogue spectrum is
the mean spectrum of four Sun-like stars (three stars of the Hyades cluster and
16 Cyg B), and normalised at 550 nm. The wavelength range of the average
spectra has further been adapted to
\SIrange{\GaiaWaveMin}{\GaiaWaveMax}{n\meter}, with \NGaiaWave{} bands.
\footnote{Information retrieved from Gaia Data Release 4
Documentation release 1.0, available at
\url{https://gea.esac.esa.int/archive/documentation/GDR4/index.html}. We refer to this as GDR4D from here on.}

The reddening of the Gaia reflectance spectra was noted already in their first release: compared with ground-based spectra, the DR3 spectra appear too red \parencite{i_Gaia_i_Data_None_2023}. \textcite{AsteroidsReflTinaut2023} traced part of this reddening to the solar analogues, which do not behave like the Sun below \SI{500}{n\meter} and therefore redden the spectra in that region. Several studies comparing the DR3 spectra with ground-based data further found a reddening between 700 and \SI{1000}{n\meter} \parencite{IGaiaISeaGalini2023,SpectralAnalysOszkie2023,JaMONCITO_the_Morate_2026,Taxonomy_of_14_Tinaut_2026}. \textcite{SpectralAnalysOszkie2023} showed that the reddening shifts the centre of the \SI{1}{\micro\meter} absorption band of V-type asteroids. This spurious rise in reflectance towards the \SI{1}{\micro\meter} band is thus particularly problematic for the mineralogical interpretation and the taxonomic classification of the spectra, as this region separates classes such as S and V or X and D \parencite{1984PhDT.........3T,2002Icar..158..146B,AnExtensionOfDemeo2009,AsteroidTaxonoMahlke2022}. It further affects space weathering studies \parencite{ModelingAsteroBrunet2006,Solar_wind_as_t_Vernaz_2009}. As we show below (\Cref{fig:triple}), DR4 is less red than DR3, by about \SI{0.5}{\percent/100n\meter}, but its relative reddening depends on the reference survey and on the brightness of the asteroid.

In this Letter, we retrace the DR4 pipeline from the epoch spectra, identify the causes of the reddening towards \SI{1}{\micro\meter}, confirm the bias of the solar analogue beyond \SI{850}{n\meter} with HST spectra, and correct the causes. We validate the correction against three ground-based surveys in the visible: the Eight-Color Asteroid Survey (ECAS; \cite{Zellner1985ECAS}), the Small Main-Belt Asteroid Spectroscopic Survey (SMASS; \cite{Bus2002TheObservations}), and the Small Solar System Objects Spectroscopic Survey (S3OS2; \cite{Lazzaro2004SOS}).

\section{Results and discussion}%
\label{sec:results}%

\subsection{Asteroids in Gaia DR4 are systematically too red}%
\label{sec:results:causes}%

\begin{figure}[t]
  \centering
  \includegraphics[width=1\textwidth]{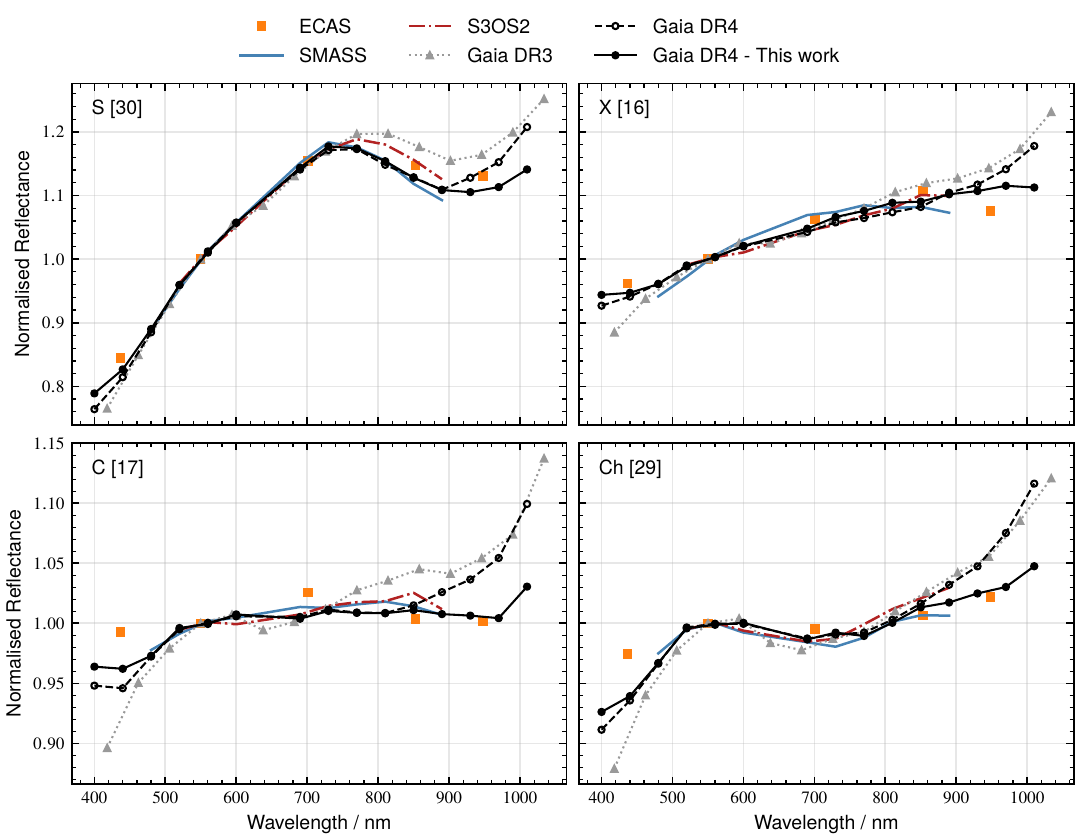}
  \caption{{\bf Gaia DR4 asteroid spectra are reddened compared to ground-based surveys.}
    Median reflectance spectra of the asteroids observed by ECAS, SMASS and S3OS2, grouped into taxonomic classes (parentheses give number of asteroids per class), normalised at 550\,nm: ECAS (orange squares), SMASS (blue solid line), S3OS2 (red dash-dotted line), Gaia DR3 as published (grey triangles), Gaia DR4 as published (black open circles) and corrected (this work, black filled circles).}
  \label{fig:triple}
\end{figure}

We retrieved the mean reflectance spectra of the \NAsteroidsWithMeanSpectrum{} asteroids in DR4 and compared them with the median spectra of the same asteroids in ECAS, SMASS, and S3OS2 using \texttt{classy} \parencite{SimplifiedAcceMahlke2024}. \Cref{fig:triple} shows the median spectra of the 92 asteroids present in all three surveys as well as in Gaia DR3 and Gaia DR4. In \Cref{fig:classes_smass,fig:classes_s3os2,fig:classes_ecas}, we show the same comparison for all asteroids in each survey.

The Gaia DR4 spectra are systematically redder than all three surveys, by up to 10\% at \SI{1010}{n\meter} (\Cref{fig:triple}). Compared with DR3, the reddening has overall reduced. However, it is still present and impacting the interpretation of the spectra. The cause of this reddening is investigated in the following sections. Other potential systematics that are apparent in \Cref{fig:triple}, like the dip in the C and Ch median spectra around \SI{690}{n\meter} and the noisy near-UV behaviour, are not considered in this Letter.

Asteroids reflect the light of the Sun. For a given asteroid, the flux in one of its epoch spectra is $f_\mathrm{ast}(\lambda) = R(\lambda)\,S(\lambda)\,T_\mathrm{ast}(\lambda)$: its reflectance $R$, times the solar spectrum $S$, times the throughput $T_\mathrm{ast}$ of the instrument at the time of the epoch. Gaia cannot observe the Sun, so the Gaia \ac{DPAC} uses solar analogues instead \parencite[][GDR4D]{i_Gaia_i_Data_None_2023}, stars with a spectrum close to that of the Sun, whose flux is $f_\mathrm{sa}(\lambda) = S_\mathrm{sa}(\lambda)\,T_\mathrm{sa}(\lambda)$, where $S_\mathrm{sa}\approx S$. Dividing the two gives
\begin{equation}
  \frac{f_\mathrm{ast}(\lambda)}{f_\mathrm{sa}(\lambda)} = R(\lambda)\,\frac{T_\mathrm{ast}(\lambda)}{T_\mathrm{sa}(\lambda)}.
  \label{eq:reflectance}
\end{equation}
Thus, the spectral ratio recovers the reflectance only if (1) any residual difference between the solar analogue and the true solar spectrum is negligible and (2) both were measured with the same throughput, $T_\mathrm{ast} = T_\mathrm{sa}$. Both conditions are met closely for most purposes. The DR4 epoch spectra, however, allow us to refine them further, and we show in the following sections that the remaining small departures from each account for the reddening of the asteroid spectra.

\subsection{The bright solar analogue makes asteroids too red beyond \SI{850}{n\meter}}%
\label{sec:results:analogue}%
\label{subsub:brightness}%

For DR4, the \ac{DPAC} built the solar analogue from four stars: Hyades~64 (HD28099), Hyades~106 (HD29419), Hyades~142 (HD30246) and 16~Cyg~B (HD186427). Their spectra are calibrated to a fixed reference state of the instrument and averaged (GDR4D, Section~12.3.8.1), so $S_\mathrm{sa}$ is the mean spectrum of these four stars. Every epoch spectrum of every asteroid is divided by it.
The four stars are bright, G = 6--8, while the asteroids are faint: their median brightness is G = 19, and 97\% of them are fainter than G = 17. Gaia observes bright and faint sources differently. To avoid saturating the detector, Gaia reads bright sources with shorter exposures, so-called gates \parencite{The_Prusti_2016}. In the DR4 asteroid epoch spectra, all epochs brighter than G = 10 are gated, and none fainter than G = 11.5.

\begin{figure}[t]
  \centering
  \includegraphics[width=1\textwidth]{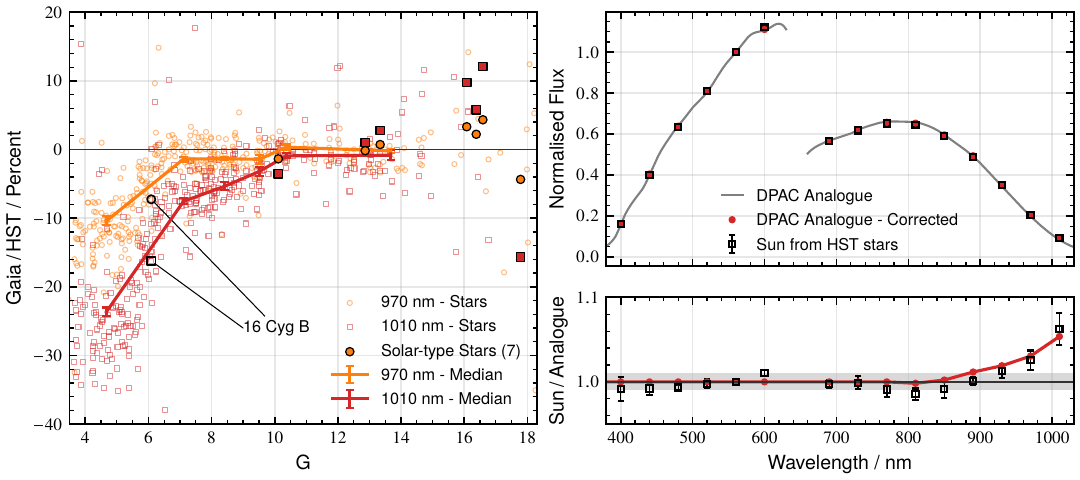}
  \caption{{\bf The DPAC solar analogue is correct for faint objects only up to 850\,nm.}
  (Left) Bright stars lack red light. Gaia DR4 spectrum of a star divided by its HST spectrum, at 970\,nm (orange circles) and 1010\,nm (red squares), against G, for 408 stars. Values are relative to a straight line over 480--850\,nm. Lines: medians. Filled markers: the seven stars used in (b), see text.
    (Right) Top: the published DPAC solar analogue (grey line), the Sun as Gaia would see it if it was faint, derived from the seven HST stars for confirmation of the bias (black markers), and the analogue corrected with faint solar twins observed by Gaia (red markers). Bottom: the same, divided by the published analogue. Grey band: $\pm 1$\%. The analogue is correct up to 850\,nm, and its flux is underestimated beyond, as confirmed by the HST stars (black markers). The correction (red line) addresses this bias.}
  \label{fig:brightness_hst}
\end{figure}

This difference in observing modes is the first cause of systematic reddening we identified. \textcite[Sect.~7.3, Fig.~12]{Gaia_Data_Relea_Monteg_2026} report that the DR4 spectra of heavily gated stars lack red light, by up to about 10\% near \SI{1}{\micro\meter}, and that fainter stars are not affected.
We confirm this deficit with stars whose spectra were measured independently by the Hubble Space Telescope (HST; \Cref{fig:brightness_hst}, left). For 408 stars from CALSPEC \parencite{Techniques_and_Bohlin_2014} and NGSL \parencite{Hubble_s_Next_G_Heap_2006} repositories, we divide the Gaia \ac{DR4} calibrated mean spectrum by the HST/STIS spectrum of the same star. \Cref{fig:brightness_hst} shows that the Gaia flux of bright sources at \SI{970}{n\meter} and \SI{1010}{n\meter} is systematically smaller than that of the HST spectra. Bright stars lack red light, and the deficit fades out only at G $\approx$ 10.5. One of the four analogues used for DR4 asteroid processing, 16~Cyg~B, has a CALSPEC spectrum: its Gaia spectrum lacks 16\% of its flux at \SI{1010}{n\meter}.

The flux of an analogue built from such stars is underestimated beyond \SI{850}{n\meter} for faint objects, and every faint asteroid divided by it is systematically reddened. We next confirm this bias directly and determine at which wavelengths it occurs (\Cref{fig:brightness_hst}, right). For this, we need the spectrum Gaia would record if it observed the Sun as faint as an asteroid. We take seven faint CALSPEC stars of solar colour (G = 10--18) and reduce their BP/RP epoch spectra exactly like those of asteroids, including the division by the published analogue. For an exact copy of the Sun, the result would be the bias of the analogue for a faint object. As no star is an exact copy of the Sun, we divide the HST spectrum of each star by the TSIS-1 solar spectrum \parencite{The_TSIS_1_Hybr_Coddin_2021} to quantify the difference and divide it out of the Gaia result (\hyperref[sec:methods:hst]{Methods}). The median over the seven stars, $K(\lambda)$, is the ratio of the Sun as Gaia would see it as faint object to the published analogue. The published analogue multiplied by $K$ is the ``Sun from HST stars'' in \Cref{fig:brightness_hst}. Overall, the published analogue and the Sun from HST stars agree well (\Cref{fig:brightness_hst}, top right): the two are hardly distinguishable, and the differences only become visible in their ratio (bottom right). Up to \SI{850}{n\meter}, $K$ is 1 within about 1.5\%, so the published analogue is a good representation of the Sun at these wavelengths. Beyond \SI{850}{n\meter}, $K$ rises gradually, to about 6\% at \SI{1010}{n\meter}. Faint asteroids divided by the published analogue are therefore too red at larger wavelengths, and their reflectance rises spuriously towards the \SI{1}{\micro\meter} band.

Because more than 99.9\% of the asteroids with a mean spectrum in \ac{DR4} are
fainter than G = 11.5 and are therefore observed without gates, unlike the four
analogues, this bias affects practically every asteroid spectrum in \ac{DR4},
and it affects all of them in the same way: unlike random noise, it does not average
out over the epochs of an asteroid.

The seven HST stars confirm and locate the bias, but they are too few to correct it: at \SI{1010}{n\meter}, they scatter by several percent. We therefore correct the bias with 155 faint solar twins (G = 11.5--15.2, never gated): stars that are near-copies of the Sun and whose temperatures, metallicities and surface gravities come from the ground-based spectroscopic surveys APOGEE and GALAH (\hyperref[sec:methods:faintsa]{Methods}). The twins are reduced like asteroids (i.e. divided by the DPAC solar analogue), and a fit to their parameters gives the bias of the analogue for an exact copy of the Sun. Following the HST result, we keep the published analogue up to \SI{770}{n\meter} and take the twins' result only beyond \SI{770}{n\meter}, phased in between 770 and \SI{850}{n\meter}. Asteroid epochs brighter than G = 9.5 are gated like the analogue stars, so we reduce the correction for them linearly, from its full value at G = 9.5 to zero at G = 8.0. The corrected analogue (red in \Cref{fig:brightness_hst}, right) agrees with the Sun from HST stars within the uncertainties, an independent check of the correction.

The systematic identified here is likely not the cause of the reddening of the DR3
asteroid spectra. In DR3, the systematics of bright stars were colour-dependent
and lay in the blue part of the BP spectra. DR4 removed them, but shows new
systematics beyond \SI{850}{n\meter} that depend on the brightness of the
source and on its gate \parencite[Fig.~10]{Gaia_Data_Relea_Monteg_2026}.

\subsection{Ice on the mirrors reddens the epoch spectra over time}%
\label{sec:results:ice}%
\label{subsub:temporal}%

The second condition, $T_\mathrm{ast} = T_\mathrm{sa}$, is also affected by
how the epoch spectra are calibrated. The analogue is calibrated to a fixed reference state of the
instrument, $T_\mathrm{ref}$. The asteroid epoch spectra in DR4, however, are only
partially calibrated: they are corrected for bias, background and geometry, but
not for the changes of the instrument with time, telescope and CCD row (GDR4D,
Section~5.3.4). Each asteroid epoch in DR4 therefore carries the throughput of
the moment and the configuration in which it was observed.

Water released by the spacecraft freezes onto the cold mirrors of the
telescopes \parencite{The_Prusti_2016}. The ice absorbs and scatters blue light more than red, so spectra
observed through it become redder \parencite{i_Gaia_i_Riello_2018}. The ice is removed by heating the
telescopes, referred to as decontamination. During the timespan covered by the observations in DR4,
decontaminations started on 23 September 2014, 3 June 2015 and 22 August 2016
(GDR4D, Section~1.3.4.2).

\begin{figure}[t]
  \centering
  \includegraphics[width=1\textwidth]{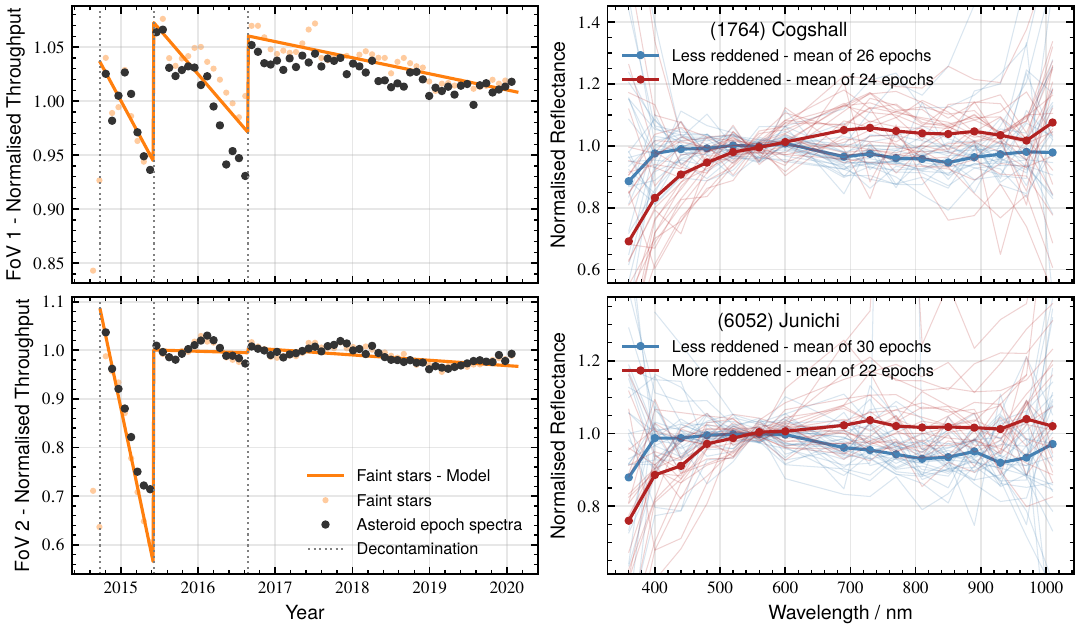}
  \caption{{\bf Ice on the optics reddens the epoch spectra.}
    (Left) Throughput at 400\,nm relative to 550\,nm against time, for the two \acp{FoV}. Black points: 30-day means of the epochs of asteroids brighter than G = 16.5, each relative to the median of its asteroid; light orange points: faint calibration stars; orange line: the throughput model fitted to them; dotted lines: decontaminations.
    (Right) Uncorrected epoch reflectances of (1764) Cogshall (G = 16.7, 50 epochs) and (6052) Junichi (G = 16.7, 52 epochs), split by the reddening the faint-star model predicts for each epoch: throughput at 890\,nm over 480\,nm above 1.03 (red, more reddened) or below (blue, less reddened). Thin lines: single epochs, median per band. Thick lines: mean spectrum of each group, computed like the published one.}
  \label{fig:causes}
\end{figure}

\Cref{fig:causes}a,b shows how the throughput changed over the mission,
separately for the two telescopes (\acp{FoV}). We plot the throughput at
\SI{400}{n\meter}, where the ice absorbs most, relative to
\SI{550}{n\meter}, against time. The black points are measured on the
asteroids themselves: each of the 49,531 epoch spectra of the 1,743 asteroids brighter than G = 16.5 is
divided by the median spectrum of its asteroid, so that its own colour cancels
and only the change of the instrument remains, and these ratios are averaged in
30-day bins. The light orange points show the same for faint calibration
stars, and the orange line the throughput model we fit to them (see below).
Dotted vertical lines mark the decontaminations.

In both telescopes, the throughput falls between two decontaminations and
recovers after each: it is a function of time, $T(\lambda, t)$. The two
telescope mirrors collect ice at different rates. Relative to \SI{550}{n\meter}, the throughput of
\ac{FoV}~2  at \SI{400}{n\meter} fell by up to 47\% before the decontamination
of June 2015, that of \ac{FoV}1 by 12\%. The telescopes also differ
permanently, by 2.5--5\% at \SI{400}{n\meter}, and the seven CCD rows respond
slightly differently (\hyperref[sec:methods:data]{Methods}). The throughput of
an asteroid epoch is therefore $T_\mathrm{ast} = T(\lambda, t, \mathrm{FoV},
r)$, with $r$ the CCD row.

For stars, the \ac{DPAC} corrects these variations with millions of calibration
stars. In the DR4 asteroid epoch spectra, the variations remain, while $T_\mathrm{ref}$ in the flux of
the analogue is constant. An epoch observed when the ice was thick comes out
too red, while one observed just after a decontamination should present the accurate slope. The mean
spectrum of an asteroid inherits the mix of its epochs. \Cref{fig:causes}
shows this for (1764) Cogshall (G = 16.7, 50 epochs) and (6052) Junichi (G = 16.7, 52 epochs). We split its epochs by the
reddening that our model of $T(\lambda, t, \mathrm{FoV}, r)$ predicts for each
of them. The 25 epochs predicted to be strongly reddened, 18 of them in \ac{FoV}~2,
give a mean spectrum that is 8\% lower at \SI{400}{n\meter} and 7\% higher at
690--\SI{850}{n\meter} than the mean of the other 39 epochs, and steeper by
2.9\,\%/100\,nm.

To correct this, we need to quantify $T(\lambda, t, \mathrm{FoV}, r)$ for every epoch.
We therefore model the throughput of every asteroid epoch with 4,000 faint stars from six regions of the sky. Like the asteroids, they are observed without gates. Because Gaia's scanning law observes each region of the sky only on certain dates, several regions are needed to cover every 30-day window of the mission. We establish that six regions suffice and that more stars would not improve the correction (\hyperref[sec:methods:thr]{Methods}). The model is linear in time between decontaminations, separate for the two telescopes, with one fixed factor per CCD row. We note that a more detailed model that follows the short-term variations in \Cref{fig:causes}a,b improved the results, yet only marginally. Each asteroid epoch is then divided by the analogue as it would have looked at that moment. On asteroids not used for the fit, the spread between the CCD rows drops from \SI{3.6}{\percent} to \SI{0.5}{\percent} at \SI{400}{n\meter} and from \SI{3.8}{\percent} to \SI{0.3}{\percent} at \SI{970}{n\meter} (\Cref{fig:ccd_rows}).

The correction changes the slope of a single asteroid by 0.45\,\%/100\,nm (RMS), and that of 99\% of the asteroids by less than 1.7\,\%/100\,nm. The few asteroids observed mostly before the decontamination of June 2015, when the ice was thickest, change by about 2\,\%/100\,nm and by up to 4.4\,\%/100\,nm, based on the throughput model (\Cref{fig:causes}). Averaged over many asteroids, epochs of different times largely compensate each other: the ice mostly adds scatter between asteroids. Instead, the correction primarily makes individual spectra more accurate: it removes an error that differs from asteroid to asteroid, depending on when each was observed, and it reduces the scatter of the epochs around their mean by 4--9\%.

\subsection{The corrected spectra lie between the ground-based surveys}%
\label{sec:results:references}%

We compare the corrected spectra with three ground-based references: the eight-colour photometry of ECAS and the spectra of SMASS and S3OS2 (\Cref{fig:triple}; \Cref{fig:classes_smass,fig:classes_s3os2,fig:classes_ecas}). The correction acts mainly beyond \SI{850}{n\meter}, where the excess of the published spectra against ECAS and SMASS disappears. The throughput correction barely changes the median spectra, as it mostly removes scatter between asteroids. Against S3OS2, the published spectra were not too red beyond \SI{850}{n\meter}, and the corrected ones are slightly low there.

The three references disagree with each other by about as much as the correction, both in slope and towards \SI{1}{\micro\meter}. The corrected Gaia spectra lie between the two spectroscopic surveys, SMASS being bluer and S3OS2 redder, and agree with the photometry of ECAS. Gaia DR3 was redder than all three.

In this work, we only addressed the reddening systematic. Different
systematics remain. The linear throughput-over-time model misses about 1\% in
RP in the first three months after a decontamination, and the refocusing
events (GDR4D, Section~1.3.4.2) are not modelled. Further, the corrected
spectra are low at the blue end against ECAS, the faintest asteroids show a
dip at \SI{600}{n\meter}, and a weak trend of the slope with brightness
remains against SMASS and S3OS2.

We will make the dataset available online on Zenodo as the ``Gaia FourTune
Dataset'' upon acceptance of this Letter. It contains the corrected mean
spectra of all \NAsteroidsWithMeanSpectrum{} asteroids, with the same format
and units as the published ones.

\section*{Acknowledgements}
The authors thank Marjorie Galinier for feedback on the draft that greatly improved the manuscript.

This work has made use of data from the European Space Agency (ESA) mission
Gaia (\url{https://www.cosmos.esa.int/gaia}), processed by the Gaia Data Processing
and Analysis Consortium (DPAC,
\url{https://www.cosmos.esa.int/web/gaia/dpac/consortium}). Funding for the DPAC has
been provided by national institutions, in particular the institutions
participating in the Gaia Multilateral Agreement.

This work has made use of the Python package GaiaXPy, developed and maintained by members of the Gaia Data Processing and Analysis Consortium (DPAC), and in particular, Coordination Unit 5 (CU5), and the Data Processing Centre located at the Institute of Astronomy, Cambridge, UK (DPCI).

\section*{Open science declarations}

\noindent\textbf{Author contributions.}
MM: formal analysis, methodology, software, visualisation, writing -- original draft. All authors: conceptualisation, data curation, funding acquisition, investigation, project administration, resources, supervision, validation, writing -- review \& editing.

\noindent\textbf{Code availability.}
Upon acceptance of the manuscript, we will publish the code to reproduce the analysis presented here, create the figures, and to compute corrected epoch and mean spectra of asteroids with Gaia DR4.

\noindent\textbf{Data availability.}
Upon acceptance of the manuscript, the corrected mean spectra of all 100,608 asteroids will be made available on Zenodo as the ``Gaia FourTune Dataset''.

\noindent\textbf{Funding.}
RB acknowledges financial support by the Centre National d'\'Etudes Spatiales.

\noindent\textbf{Competing interests.}
The authors declare that they have no known competing financial interests or
personal relationships that could have appeared to influence the work reported
in this paper.

\section{Methods}%
\label{sec:methods}%

\subsection{Usage of Artificial Intelligence}%

In all parts of the method, we used the large language model Claude (Anthropic)
to assist in the investigation of systematics, in the exploration of datasets,
the creation of analysis scripts, and the generation of code to create figures. In particular,
Claude was used in the initial exploration of the DR4 pipeline and
identification of potential sources of reddening. Finally, Claude was used to
assist in the editing of the manuscript.

We have verified the accuracy and validity of the AI-generated content and take
full responsibility for any remaining errors in the analysis.

\subsection{Data and reproduction of the DR4 pipeline}%
\label{sec:methods:data}%

We use the epoch spectra of the asteroids (\texttt{Sso\allowbreak Xp\allowbreak Epoch\allowbreak Spectrum}), the outcome and integrated fluxes of each transit (\texttt{Sso\allowbreak Observation}), the published mean reflectance spectra (\texttt{Sso\allowbreak Reflectance\allowbreak Spectrum}) and the solar analogue from the DR4 archive.\footnote{\url{https://cdn.gea.esac.esa.int/?prefix=Gaia/gdr4/}} The dispersion function, which converts the sample positions of an epoch spectrum into wavelengths, is not in the archive. We take it from GaiaXPy (version 3.0). For 471 asteroids, the archive files the epoch spectra under a different \texttt{source\_id}, which we instead recover by their \texttt{transit\_id}.

We reproduce the pipeline as follows. We keep the transits with outcome 0, i.e.\ those the DR4 pipeline accepted for the mean spectra (\texttt{spectrophotometric\_\allowbreak outcome\_\allowbreak transit} = 0 in \texttt{Sso\allowbreak Observation}). We convert each epoch spectrum to wavelength, divide it by the analogue and normalise it at 525--\SI{575}{n\meter}. Per band ($\pm$\SI{20}{n\meter}), we pool the samples of all epochs, clip them twice at 2.5 times the median absolute deviation, and take the weighted mean. The mean spectrum is normalised at \SI{550}{n\meter}. The reproduced spectra agree with the published ones to 0.0065 (RMS) for G $<$ 17, and within 2\% at the edge bands of bright asteroids.

The focal plane has seven rows of CCDs, which differ in their response by 3--4\% at 400 and \SI{970}{n\meter}. An asteroid with 20--60 epochs falls unevenly on them, so its mean spectrum depends on which rows observed it (\Cref{fig:ccd_rows}).

We call the archive spectra ``published'', our reproduction without corrections ``reproduced'', and our reproduction with both corrections ``corrected''.
\subsection{The instrument response per epoch}%
\label{sec:methods:thr}%

We take the calibration stars from the DR4 golden sample of epoch spectra (\texttt{Xp\allowbreak Epoch\allowbreak Spectrum\allowbreak Golden\allowbreak Sample}). It is distributed in files of about 330\,MB, each containing the stars of one HEALPix region of the sky, so that the sample is downloaded one region at a time. We select stars of G = 14--16, which are never gated, not variable, with RUWE $<$ 1.4 and a star probability above 0.9, and take 500 stars from each of eight files in six sky regions: 4,000 stars with 320,000 epochs and BP$-$RP = 0.7--1.5. Several regions are needed because Gaia's scanning law observes a patch of the sky only on certain dates: one region covers 46--86\% of the 30-day windows of the mission, six regions all of them. The regions were chosen to complete the time coverage. With 4,000 stars, the bootstrap uncertainty of the correction is below 0.05\% per band, far below the noise of a single asteroid. A full-sky sample would cost terabytes of downloads without improving the correction.

Each epoch of a star is divided by the median spectrum of the star and normalised at \SI{550}{n\meter}, so that only the changes of the instrument remain. Per wavelength node and telescope, we fit these ratios linearly in time between decontaminations, with 3$\sigma$ clipping, and smooth the result over $\pm$\SI{20}{n\meter}. The CCD row of each epoch follows from its \texttt{transit\_id}. The factor of a row is the median residual after the time model, per row, wavelength, photometer and telescope, normalised to the mean over the rows and constant in time. Each sample of each asteroid epoch is then corrected as $R = (f_\mathrm{ast} / f_\mathrm{sa}) \cdot T_\mathrm{ref} / T(\lambda, t, \mathrm{FoV}, r)$ (\Cref{eq:reflectance}).

\subsection{The Sun from HST stars}%
\label{sec:methods:hst}%

The HST spectra come from CALSPEC \parencite{Techniques_and_Bohlin_2014} and NGSL \parencite{Hubble_s_Next_G_Heap_2006}. We match the stars to DR4 by position. For the Sun from HST stars, we use CALSPEC stars of solar colour (BP$-$RP = 0.6--1.0) and G $\geq$ 10 with at least five epoch spectra. NGSL is not used: for the same kind of stars, it is 5--7\% higher at 970--\SI{1010}{n\meter}, most likely because its narrow slit loses red light \parencite{The_HST_STIS_Ne_Gregg_2006}. Seven stars remain (G = 10.1--17.8): P330E, P177D, BD+29~2091, C26202, SNAP-2, SF1615+001A and NGC2506-G31. We reduce their epoch spectra like asteroid epochs and take the median per band. We then average the HST spectrum of each star and the TSIS-1 solar spectrum \parencite{The_TSIS_1_Hybr_Coddin_2021} into the same bands and divide them. The ratio of the two, normalised at \SI{560}{n\meter}, is $K(\lambda)$ for that star. $K$ is the median over the seven stars, with a bootstrap uncertainty over the stars..

\subsection{The solar analogue beyond \SI{850}{n\meter} from faint solar twins}%
\label{sec:methods:faintsa}%
\label{sec:methods:edge}%

We select solar twins from APOGEE DR17 \parencite{The_Seventeenth_Abdurr_2022} and GALAH DR4 \parencite{The_GALAH_surve_Buder_2025}, whose parameters come from ground-based spectroscopy. A twin lies within \SI{100}{K} of the Sun in temperature and within 0.1\,dex in metallicity, is a dwarf, has G = 11.5--16 (never gated) and limited reddening (E(BP$-$RP) $<$ 0.02, from the 3D dust map of \textcite{A_parsec_scale_Edenho_2024}). Candidate binaries are removed using different flags or criteria provided by the surveys. We take the temperature of the Sun on each survey's own scale, which for APOGEE is 77\,K below the nominal 5772\,K. Otherwise, the result would be too blue. 155 twins remain (G = 11.5--15.2).

The twins are reduced like asteroids, including the throughput correction, and divided by the published analogue. Per band, we fit their values linearly in temperature, metallicity, surface gravity and reddening, with the reddening term from the extinction law of \textcite{Correcting_for_Fitzpa_1999}, and evaluate the fit for the Sun.

We take the twins' result only beyond \SI{770}{n\meter}: the rise of the fit above a straight line over 480--\SI{850}{n\meter}, phased in between 770 and \SI{850}{n\meter}. Below \SI{770}{n\meter}, the published analogue is unchanged, as the HST stars show it to be correct there. The correction is $+0.2$, $+1.9$, $+3.1$ and $+5.4$\% at 850, 930, 970 and \SI{1010}{n\meter}. For asteroid epochs brighter than G = 9.5, which are gated like the analogue stars, we reduce it linearly, to zero at G = 8.0, based on the required bias observed in solar twins of G magnitude between 6 and 10.. The same correction from twins with parameters from Gaia's Radial Velocity Spectrometer \parencite{Gaia_Data_Relea_Sartor_2026} agrees within 1\% at \SI{1010}{n\meter}, and the Sun from HST stars within its uncertainties.

\subsection{Uncertainties}%
\label{sec:methods:uncertainties}%

We estimate the uncertainty of each corrected spectrum by repeating the reduction with one component changed at a time and adding the changes in quadrature. The components are the noise of the band means, the calibration stars of the throughput correction (bootstrap over the stars), and the correction of the analogue (bootstrap over the twins, and variations of their temperature scale, reddening, fit and form). The latter is common to all asteroids and known to about $\pm 1$\% at \SI{1010}{n\meter} and $\pm 0.1$\,\%/100\,nm in slope.

Per asteroid, the median uncertainty of the slope is 0.16\,\%/100\,nm, from 0.06 for G $<$ 14 to 0.50 for G $>$ 18. Every asteroid fainter than G = 14 is limited by its own photon noise. Not included are the absolute slope of the analogue, the extrapolation beyond G = 16, the remaining systematics and correlations between bands.

\subsection{Comparison with the references}%
\label{sec:methods:comparison}%

We retrieve the reference spectra with \texttt{classy} \parencite{SimplifiedAcceMahlke2024}.\footnote{\url{https://classy.readthedocs.io}} The SMASS and S3OS2 spectra are normalised to their mean reflectance between 530 and \SI{570}{n\meter}, as the DR4 spectra are, and averaged into the DR4 bands. ECAS is normalised at its v filter (\SI{550}{n\meter}) and compared at its filter wavelengths, onto which we interpolate the Gaia spectra linearly. For each asteroid, all datasets use the same points. We keep all bands of the DR4 spectra, published and corrected, including those flagged 2 as less reliable (GDR4D, Section 12.3.8.4), as the spectra of some classes would otherwise be truncated in the near-UV. We fit slopes over 550--\SI{853}{n\meter} for ECAS, 480--\SI{890}{n\meter} for SMASS and 520--\SI{890}{n\meter} for S3OS2, which has no band at \SI{480}{n\meter}. Windows ending at \SI{770}{n\meter} test the result below \SI{770}{n\meter}. We split the asteroids into four bins of equal size in the median G of their used epochs. The taxonomic classes come from SsODNet \parencite{SsodnetSolarBerthi2023}\footnote{\url{https://ssp.imcce.fr/webservices/ssodnet/}} via \texttt{rocks}\footnote{\url{https://rocks.readthedocs.io/}} mostly from \textcite{AsteroidTaxonoMahlke2022}, and are independent of Gaia. Medians per band require a minimum number of asteroids, as SMASS reaches beyond \SI{900}{n\meter} only for a subset of older observations.

\printbibliography

\newpage
\section{Supplementary material}%
\label{sec:supplementary}%

\renewcommand{\thefigure}{S\arabic{figure}}
\setcounter{figure}{0}

\begin{figure}[h]
  \centering
  \includegraphics[width=\textwidth]{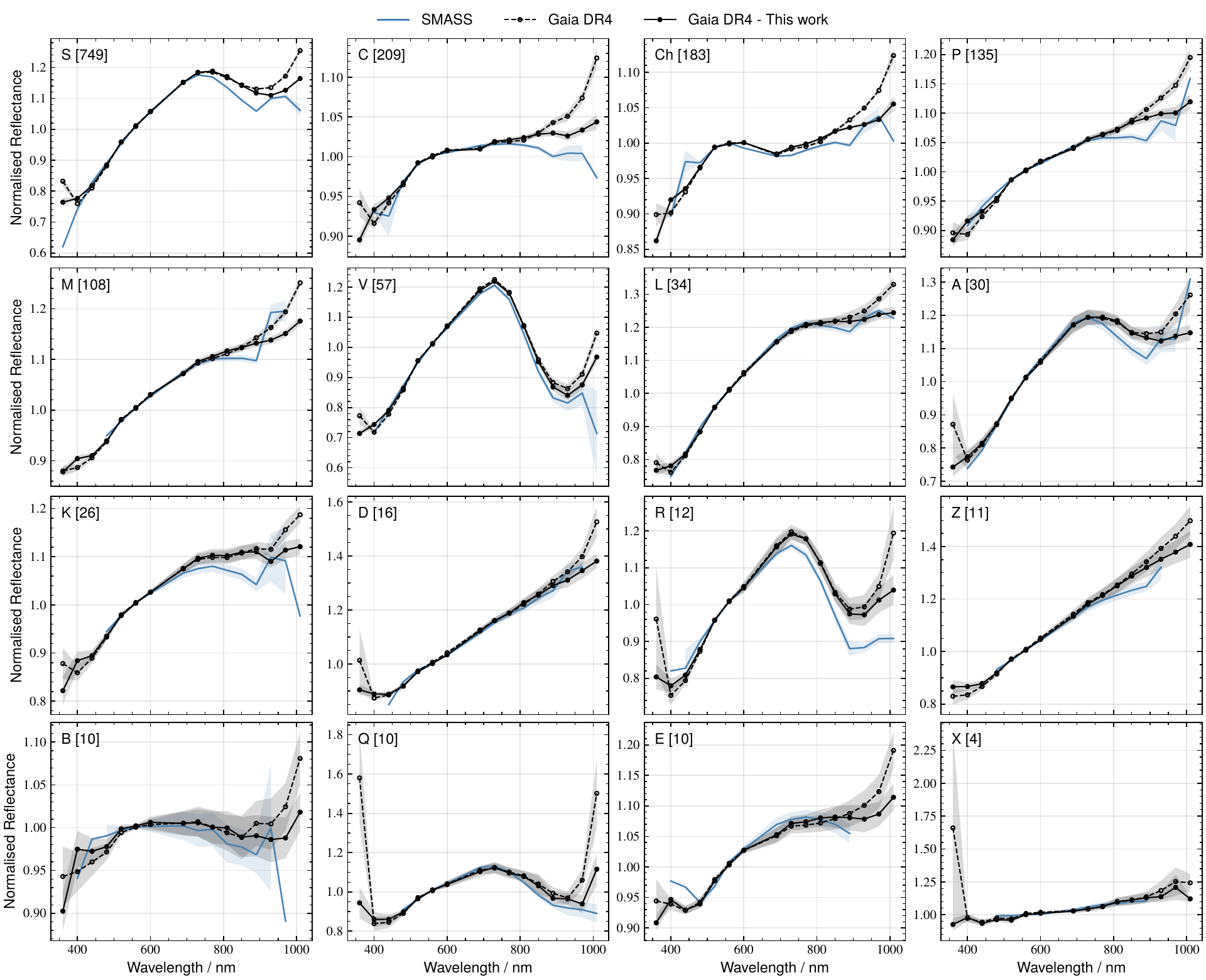}
  \caption{{\bf Gaia DR4 against SMASS per class.} Mean reflectance spectra per taxonomic class of all 1,607 asteroids in common between Gaia DR4 and SMASS, normalised at 550\,nm: SMASS (blue line), Gaia DR4 as published (open circles) and corrected (filled circles). Shaded: standard error of the mean. The number of asteroids per class is given in brackets. Classes with fewer than three asteroids are not shown.}
  \label{fig:classes_smass}
\end{figure}

\begin{figure}[t]
  \centering
  \includegraphics[width=\textwidth]{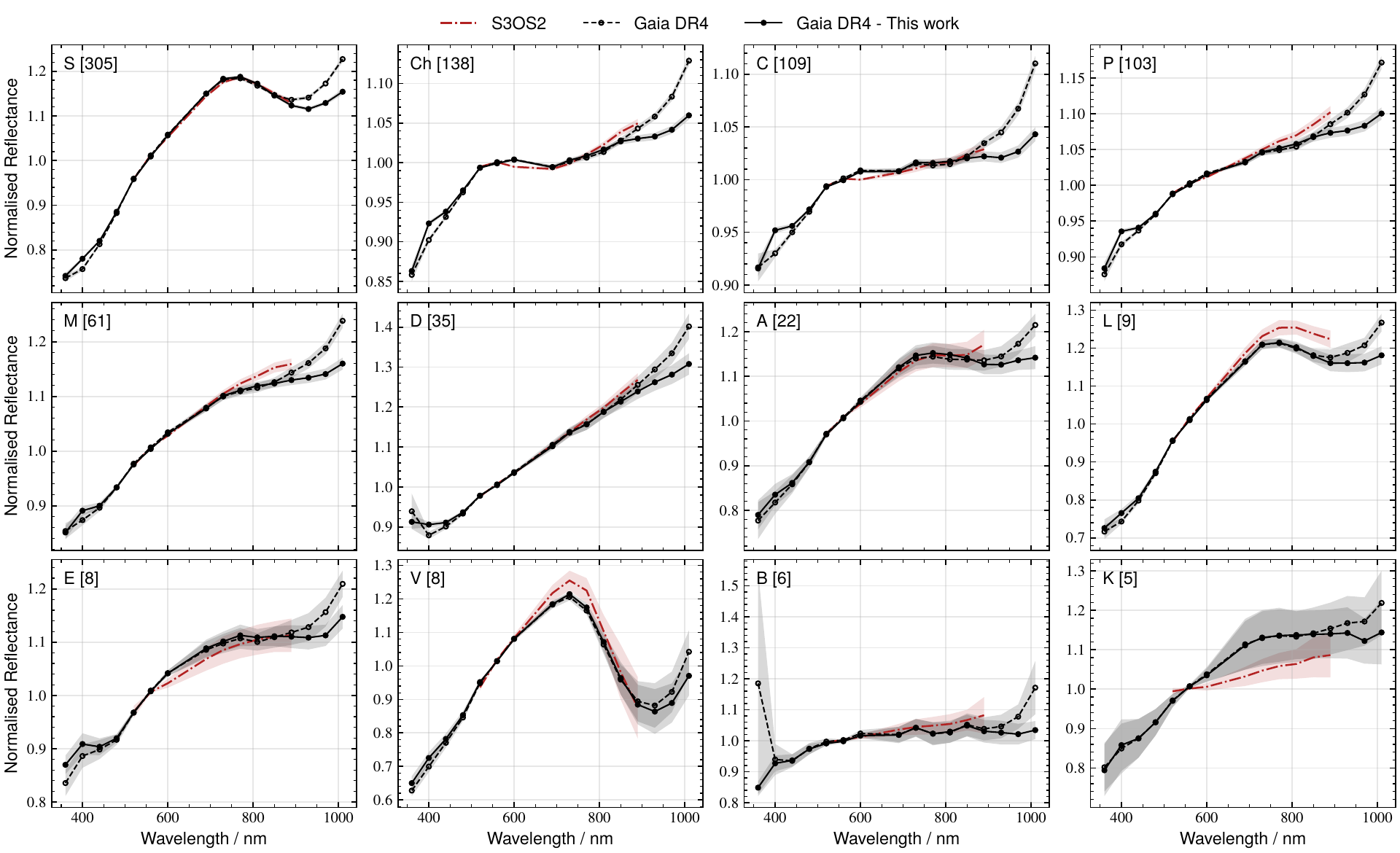}
  \caption{{\bf Gaia DR4 against S3OS2 per class.} As \Cref{fig:classes_smass}, for all 811 asteroids in common between Gaia DR4 and S3OS2.}
  \label{fig:classes_s3os2}
\end{figure}

\begin{figure}[t]
  \centering
  \includegraphics[width=\textwidth]{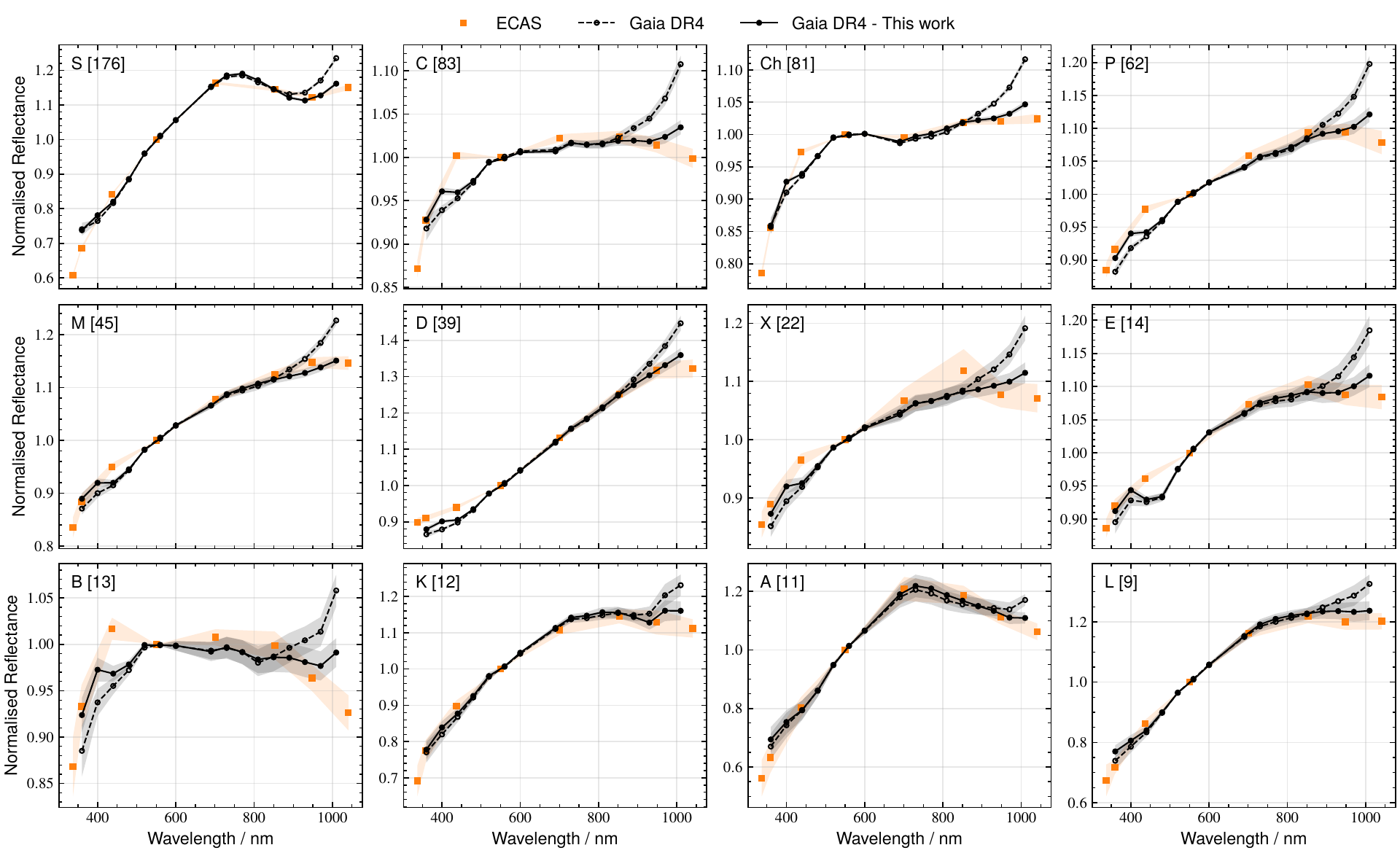}
  \caption{{\bf Gaia DR4 against ECAS per class.} As \Cref{fig:classes_smass}, for all 582 asteroids in common between Gaia DR4 and ECAS.}
  \label{fig:classes_ecas}
\end{figure}

\begin{figure}[t]
  \centering
  \includegraphics[width=0.66\textwidth]{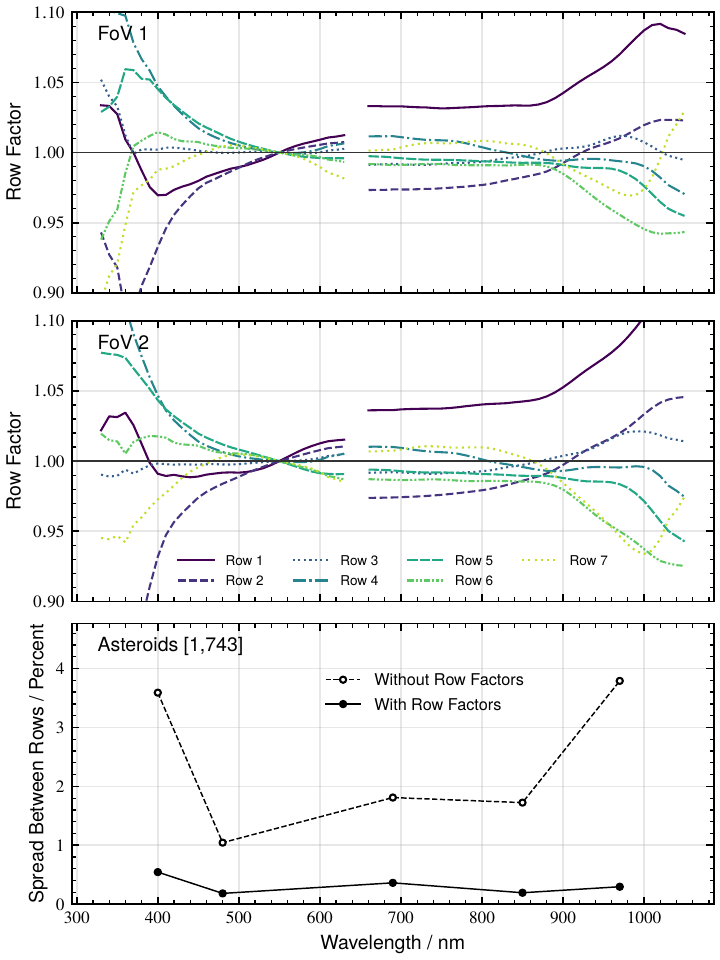}
  \caption{{\bf The seven CCD rows respond differently.}
    Top and middle: the row factors of the throughput model, measured with the faint calibration stars, for the two \acp{FoV}. Each line is the response of one CCD row relative to the mean over the seven rows, normalised at 550\,nm. BP covers the wavelengths below the gap, RP those above.
    Bottom: the spread between the rows, measured on the epoch spectra of the 1,743 asteroids brighter than G = 16.5 of \Cref{fig:causes}. For each row, we take the mean deviation of its epochs from the median spectrum of their asteroid. The spread is the RMS of these means over the seven rows, without (open circles) and with (filled circles) the row factors.}
  \label{fig:ccd_rows}
\end{figure}

\end{document}